\documentclass[11pt,a4paper]{article}
\pdfoutput=1
\usepackage[T1]{fontenc}
\usepackage{lmodern}
\usepackage[margin=2.5cm]{geometry}
\usepackage{amsmath,amssymb,amsthm}
\usepackage{graphicx,booktabs}
\usepackage{tikz}
\usetikzlibrary{arrows.meta,calc,positioning}
\usepackage[ruled,vlined]{algorithm2e}
\usepackage{authblk}
\usepackage[hidelinks]{hyperref}
\usepackage{orcidlink}
\hypersetup{pdftitle={Partial Conflict-Free Coloring on AT-Free and Permutation Graphs},
  pdfauthor={Sriram Bhyravarapu, Gautam K. Das, Kamal Santra}}
\newtheorem{theorem}{Theorem}
\newtheorem{lemma}[theorem]{Lemma}
\newtheorem{corollary}[theorem]{Corollary}
\newtheorem{example}[theorem]{Example}
\newcommand{\ON}{\mathrm{ON}}
\newcommand{\CN}{\mathrm{CN}}
\newcommand{\ind}{\mathbf{1}}
\newcommand{\CFON}{CFON\ensuremath{^*}}
\newcommand{\CFCN}{CFCN\ensuremath{^*}}
\SetAlFnt{\small}
\SetAlCapFnt{\small\bfseries}
\SetAlCapNameFnt{\small\bfseries}
\SetKw{Return}{return}
\DontPrintSemicolon
\title{Partial Conflict-Free Coloring on AT-Free and Permutation Graphs}
\author[1]{Sriram Bhyravarapu\thanks{sriramb@iitg.ac.in}}
\author[2]{Gautam K. Das\thanks{gkd@iitg.ac.in}}
\author[2]{Kamal Santra\,\orcidlink{0009-0006-5997-1452}\thanks{kamal.7.2013@gmail.com, kamal.santra@iitg.ac.in}}
\affil[1]{Department of Computer Science and Engineering\\ Indian Institute of Technology Guwahati\\ Guwahati 781039, Assam, India}
\affil[2]{Department of Mathematics\\ Indian Institute of Technology Guwahati\\ Guwahati 781039, Assam, India}
\date{}

\begin{document}
\maketitle

\begin{abstract}
In a partial conflict-free coloring, vertices may remain uncolored, and every prescribed neighbourhood must contain a color that occurs exactly once. We prove that, for both open and closed neighbourhoods, distinguishing an optimum of two from an optimum of three is NP-hard even on connected cocomparability graphs of diameter three. Both reductions encode Exact Cover by 3-Sets in the adjacencies between two cliques. For closed neighbourhoods, we replace vertices by a fixed graph so that the color counts in adjacent parts enforce the same exact-cover condition.

Every AT-free graph without isolated vertices admits a single coloring with at most three colors that satisfies both neighbourhood conventions. We construct it in linear time. For one color, the open-neighbourhood problem reduces to maximum-weight independent set on a cocomparability graph and takes $O(n+\min\{m^2,n^3\})$ time. The closed-neighbourhood case follows from efficient domination. On permutation graphs, a direct dynamic program constructs an optimum coloring for either convention in $O(n^9)$ time. We also give a diameter-two AT-free graph requiring three colors for closed neighbourhoods and identify a permutation graph whose open and closed optima are three and two, respectively.
\end{abstract}


\section{Introduction}
\label{sec:introduction}

Suppose that several transmitters can reach a receiver. It can identify a transmission on any frequency used by just one of them. In the graph model, vertices are potential transmitters, a color is a frequency, and an uncolored vertex stays silent. Every vertex still needs to hear a unique transmission. The open-neighbourhood version requires a signal from a neighbour. In the closed-neighbourhood version a vertex may also use its own signal. Frequency assignment motivated the original work of Even et al.~\cite{EvenLotkerRonSmorodinsky2003} on conflict-free coloring. The same uniqueness condition makes sense for any prescribed family of vertex sets~\cite{Cheilaris2009,PachTardos2009}.

Formally, a partial coloring of a graph $G$ is a map $f:V(G)\to\{0,1,\ldots,k\}$, where $0$ means uncolored. A vertex has a \emph{witness} if some nonzero color occurs exactly once in its prescribed neighbourhood. We write \CFON\ and \CFCN\ for the problems in which every open or every closed neighbourhood, respectively, must have a witness. Their optima $\chi^*_{\ON}(G)$ and $\chi^*_{\CN}(G)$ count the required nonzero colors. Adjacent vertices may receive the same color.

Allowing silence makes the choice of colored vertices part of the problem. Consider a star with at least two leaves. For open neighbourhoods, giving the center and one leaf the same color satisfies the whole graph. Every leaf sees the center, and the center sees the one colored leaf. Giving that color to a second leaf destroys the center's witness. For closed neighbourhoods the center alone suffices. Even with just one color, the choice of neighbourhood changes which vertices have to be selected.

\subsection{Why AT-free and permutation graphs?}

Bhyravarapu, Kalyanasundaram and Mathew~\cite{BhyravarapuKalyanasundaramMathew2025} asked about the complexity on AT-free and permutation graphs after giving algorithms for open neighbourhoods on interval and biconvex graphs. A structural reason to consider AT-free graphs comes from their paths. In a connected graph, a \emph{dominating pair} is a pair of vertices $s,t$ such that every $s$--$t$ path dominates the graph. In other words, every vertex outside such a path has a neighbour on it. Every connected AT-free graph with at least two vertices has such a pair~\cite{CorneilOlariuStewart1997}. A shortest path between its ends lets us satisfy all neighbourhoods with only three colors. This leaves a precise algorithmic question. Can we decide which graphs need the third color?

Cocomparability graphs and permutation graphs give different answers to this question. Both are AT-free. In our cocomparability construction, adjacencies between two cliques can record which elements belong to which sets in an exact-cover instance. In a permutation representation, we can order the vertices so that the neighbours across each cut are nested. For a fixed color, deciding whether a neighbourhood contains one occurrence then amounts to comparing its endpoint rank with two stored ranks. The same uniqueness requirement that encodes an exact cover in the first class can thus be checked by a sweep in the second.

Earlier results illustrate how the neighbourhood convention affects complexity. Abel et al.~\cite{AbelAlvarezDemaineFeketeGourHesterbergKeldenichScheffer2018} proved that partial open-neighbourhood coloring is NP-complete on planar bipartite graphs for each fixed $k\in\{1,2,3\}$. On split graphs the open problem is NP-complete, while an optimum closed-neighbourhood coloring can be found in polynomial time~\cite{BhyravarapuHartmannHoangKalyanasundaramReddy2024}. On interval graphs both problems are polynomial-time solvable, and their open and closed optima are bounded by three and two, respectively~\cite{BhyravarapuHartmannHoangKalyanasundaramReddy2024,BhyravarapuKalyanasundaramMathew2025}. For chordal graphs the closed problem is already NP-hard~\cite{BhyravarapuKalyanasundaramMathew2025}. Related work of Reddy~\cite{Reddy2018} and Bodlaender, Kolay and Pieterse~\cite{BodlaenderKolayPieterse2021} studies parameterized algorithms and lower bounds for conflict-free coloring.

\begin{figure}[tbp]
\centering
\resizebox{\linewidth}{!}{%
\begin{tikzpicture}[
  family/.style={draw,rounded corners=2pt,minimum height=6mm,inner xsep=4pt,
                 font=\small,align=center},
  result/.style={family,fill=black!7,thick},
  incl/.style={-{Latex[length=1.8mm]},thin},
  x=1cm,y=1cm]
  \node[result] (at) at (3.0,3.55) {AT-free};
  \node[result] (co) at (3.0,2.35) {Cocomparability};
  \node[family] (ch) at (0,2.35) {Chordal};
  \node[family] (sp) at (-.45,1.1) {Split};
  \node[family] (in) at (1.85,1.1) {Interval};
  \node[result] (pe) at (4.4,1.1) {Permutation};
  \node[family] (pi) at (1.85,0) {Proper interval};
  \draw[incl] (co)--(at); \draw[incl] (in)--(co); \draw[incl] (pe)--(co);
  \draw[incl] (in)--(ch); \draw[incl] (sp)--(ch); \draw[incl] (pi)--(in);
  \node[family] (bi) at (9.7,3.55) {Bipartite};
  \node[family] (pb) at (7.0,2.35) {Planar bipartite};
  \node[family] (cb) at (10.7,2.35) {Chordal bipartite};
  \node[family] (bc) at (10.7,1.1) {Biconvex};
  \node[family] (bp) at (8.5,0) {Bipartite permutation};
  \node[family] (cg) at (11.95,0) {Chain};
  \draw[incl] (pb)--(bi); \draw[incl] (cb)--(bi); \draw[incl] (bc)--(cb);
  \draw[incl] (bp)--(bc); \draw[incl] (cg)--(bc);
\end{tikzpicture}}
\caption{Selected inclusions among the graph classes discussed here. Arrows point from subclasses to superclasses. Shading marks the three classes studied in this paper. For the graph-class inclusions, see~\cite{BrandstadtLeSpinrad1999}.}
\label{fig:class-hierarchy}
\end{figure}
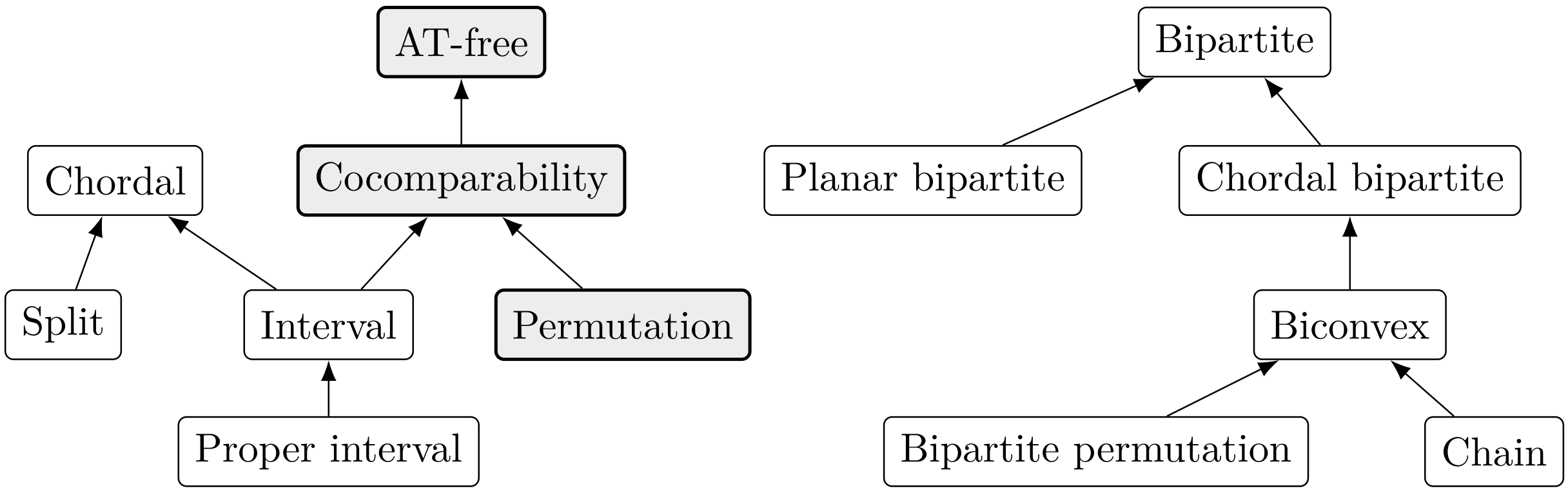

Figure~\ref{fig:class-hierarchy} places these results alongside the bipartite classes. Two colors suffice for closed neighbourhoods in any bipartite graph, by giving each side its own color. For open neighbourhoods, biconvex graphs admit a polynomial-time algorithm and need at most two colors, and a chain graph without isolated vertices needs just one if it is nonempty~\cite{BhyravarapuKalyanasundaramMathew2025}. The same work asked about open neighbourhoods on chordal bipartite graphs. On proper interval graphs both optima are at most two~\cite{BhyravarapuHartmannHoangKalyanasundaramReddy2024}.

\subsection{Our results}

Our main result is that for either neighbourhood convention it is NP-complete to decide whether the optimum is exactly two, even on connected cocomparability graphs of diameter three (Theorem~\ref{thm:unified-hardness}). Every graph produced by either reduction has optimum two or three. For open neighbourhoods, removing one pendant vertex leaves a graph whose vertices can be partitioned into two cliques. For closed neighbourhoods, a colored vertex can be its own witness, so the same graph would always admit two colors. Replacing each vertex except one by a fixed 30-vertex graph restores the exact-cover condition.

On AT-free graphs we give a linear-time construction of a common three-coloring (Theorem~\ref{thm:three-colors}). For open neighbourhoods, a one-color solution consists of endpoints of a matching. Our auxiliary graph records which matching edges can occur together. We show that it is a cocomparability graph and obtain an $O(n+\min\{m^2,n^3\})$-time algorithm. For closed neighbourhoods the one-color case is exactly efficient domination, so the known algorithm on AT-free graphs applies~\cite{BrandstadtFicurLeitertMilanic2015}.

For permutation graphs, fixed-$k$ feasibility already follows from the mim-width results of Belmonte and Vatshelle~\cite{BelmonteVatshelle2013} and Gonzalez and Mann~\cite{GonzalezMann2024}. We give a direct algorithm using the two endpoint orders. It constructs a coloring with at most $k$ colors, when one exists, in $O(n^{4k+1})$ time for fixed $k$. Testing one and two colors and using the common construction when both tests fail yields an optimum coloring in $O(n^9)$ time (Corollary~\ref{cor:unified-permutation-exact}).

Finally, the three-color upper bound for closed neighbourhoods is attained on a diameter-two AT-free graph. For open neighbourhoods, we show that a 39-vertex interval graph of Bhyravarapu et al.~\cite{BhyravarapuHartmannHoangKalyanasundaramReddy2024} is also a permutation graph. It requires three colors for open neighbourhoods and exactly two for closed neighbourhoods.

\section{Preliminaries}
\label{sec:preliminaries}

All graphs are finite, simple and undirected. Write $n=|V(G)|$ and $m=|E(G)|$. The open neighbourhood $N(v)$ consists of the neighbours of $v$, and $N[v]=N(v)\cup\{v\}$. When the graph needs to be specified we use a subscript. We write $N_0(v)=N(v)$, $N_1(v)=N[v]$, $\chi^*_0=\chi^*_{\ON}$ and $\chi^*_1=\chi^*_{\CN}$. We assign optimum zero to the empty graph. An isolated vertex makes the open problem infeasible and must itself be colored in the closed problem. On a disjoint union of feasible components the optimum is the largest component optimum, since colors can be reused. We use $\tau(t)=\min\{2,t\}$ to distinguish zero, one and at least two occurrences, and $\mathbf{1}[P]$ for the indicator of $P$.

An \emph{asteroidal triple} is an independent set of three vertices such that each two can be joined by a path avoiding the closed neighbourhood of the third. A graph is \emph{AT-free} if it contains no such triple. A \emph{cocomparability graph} is the incomparability graph of a partial order, or equivalently a graph whose complement has a transitive orientation. Every cocomparability graph is AT-free~\cite{BrandstadtLeSpinrad1999}. A \emph{permutation graph} is the intersection graph of segments joining two parallel lines, with all endpoints distinct on each line. Equivalently, it is both a comparability and a cocomparability graph~\cite{Golumbic2004}. A \emph{co-bipartite graph} is a graph whose vertices can be partitioned into two cliques.

A set $M$ is a \emph{module} if every vertex outside $M$ is adjacent to all of $M$ or to none of it. Two nonadjacent vertices with the same open neighbourhood are \emph{false twins}. In a \emph{substitution}, a vertex $v$ of a graph $Q$ is replaced by a graph $H_v$, and all edges between $H_v$ and $H_w$ are present precisely when $vw\in E(Q)$. Each replacement is a module. If the same graph $H$ replaces every vertex, we write $Q[H]$ for the resulting lexicographic product.

\section{Partial conflict-free coloring on AT-free graphs}
\label{sec:atfree}

\subsection{A common three-coloring}

Choose two distinct vertices $s,t$ in a connected graph. If every
$s$--$t$ path dominates the graph, then a shortest $s$--$t$ path
has two useful properties. Every vertex outside the path has a
neighbour on it, and two such neighbours of the same vertex can be
at most two steps apart along the path. This observation explains
why the following construction works for both kinds of neighbourhoods.

\begin{theorem}\label{thm:three-colors}
Every AT-free graph without isolated vertices admits a partial coloring
with at most three nonzero colors that satisfies both the open- and
closed-neighbourhood conditions. Such a coloring can be found in
$O(n+m)$ time. The closed-neighbourhood bound and construction also
hold for AT-free graphs with isolated vertices.
\end{theorem}

\begin{proof}
Consider a connected component with at least two vertices.
Find a dominating pair $s,t$ using the algorithm of Corneil, Olariu
and Stewart~\cite{CorneilOlariuStewart1997,CorneilOlariuStewart1999},
with $s\ne t$, and take a shortest path $P=p_0p_1\cdots p_\ell$ between them.
If an implementation returns one vertex twice, its singleton path dominates the component, so that vertex is universal and can be paired with any other vertex.
Give $p_i$ color $1+(i\bmod 3)$ and leave the other vertices uncolored.

A chord would shorten $P$, so the path is induced. Thus each endpoint has a single colored neighbour,
and the two colored neighbours of each internal path vertex have
different colors. Adding the path vertex itself to its neighbourhood
introduces a color different from those on its path neighbours. This
proves both requirements on $P$.

Now take a vertex $v$ outside $P$. Since $P$ dominates the component,
$v$ has a neighbour on $P$. If $p_i$ and $p_j$, with $i<j$, are its
first and last neighbours on $P$, then $j-i\leq 2$. Otherwise the
two-edge path $p_ivp_j$ would shorten $P$. All the path neighbours
of $v$ therefore receive different colors. They are the only colored
vertices in either $N(v)$ or $N[v]$, so each supplies a witness.

We reuse the same three colors in every nontrivial component. An
isolated vertex has empty open neighbourhood, and giving it color~1
satisfies its closed neighbourhood. Finding the components, finding
a dominating pair in each nontrivial component, and running
breadth-first search for the paths take $O(n+m)$ time altogether.
The construction is given in Algorithm~\ref{alg:atfree-three}.
\end{proof}

\begin{algorithm}[htbp]
\caption{A common three-coloring of an AT-free graph}
\label{alg:atfree-three}
\KwIn{An AT-free graph $G$ and $\varepsilon\in\{0,1\}$ specifying open or closed neighbourhoods}
\KwOut{A valid partial coloring with at most three colors, if one exists}
\If{$\varepsilon=0$ and $G$ has an isolated vertex}{
  \Return{no valid coloring}\;
}
Set $f(v)\gets0$ for each $v\in V(G)$\;
\ForEach{component $C$ of $G$}{
  \eIf{$V(C)=\{v\}$}{
    Set $f(v)\gets1$\;
  }{
    Find a dominating pair $s,t$ with $s\ne t$ in $C$\;
    Find a shortest $s$--$t$ path $p_0p_1\cdots p_\ell$ by breadth-first search\;
    \For{$i\gets0$ \KwTo $\ell$}{
      Set $f(p_i)\gets1+(i\bmod 3)$\;
    }
  }
}
\Return{$f$}\;
\end{algorithm}

\subsection{One color in open neighbourhoods}

Suppose that color~1 is the only available color, and let $S$ be the
set of vertices that receive it. For open neighbourhoods we need
$|N(v)\cap S|=1$ for every $v$. Thus $S$ is an \emph{efficient open
dominating set}~\cite{GavlasSchultz2002}, also called a
\emph{total perfect code}~\cite{KranerSumenjakPeterinRallTepeh2015}.
In particular, every vertex of $S$ has one neighbour in $S$, so
$G[S]$ is a disjoint union of edges.

Call an edge $e=uv$ \emph{legal} if $N(u)\cap N(v)=\emptyset$, and
write $C(e)=N(u)\cup N(v)$. Both endpoints belong to $C(e)$, and
each vertex in $C(e)$ is adjacent to exactly one endpoint. Form a
graph $J_G$ on the legal edges of $G$ by joining two edges $e,e'$
when $C(e)\cap C(e')\ne\emptyset$. Give $e$ weight $w(e)=|C(e)|$.

\begin{lemma}\label{lem:legal-edges}
A graph $G$ has an efficient open dominating set if and only if
$J_G$ has an independent set of total weight $n$.
\end{lemma}
\begin{proof}
Let $S$ be an efficient open dominating set and let $M=E(G[S])$.
Every edge of $M$ is legal, since a common neighbour of its endpoints
would have two neighbours in $S$. The sets $C(e)$ for $e\in M$
partition $V(G)$. Indeed, every $v\in V(G)$ has a unique neighbour $s\in S$, and $s$
belongs to exactly one edge of $M$. Thus $M$ is independent in $J_G$
and has total weight $n$.

Conversely, let $I$ be an independent set of weight $n$. Its sets
$C(e)$ are pairwise disjoint and hence partition $V(G)$. Let $S$
consist of all endpoints of the edges in $I$. For each vertex $v$,
the unique set $C(e)$ containing $v$ supplies exactly one neighbour
of $v$ in $S$, by legality. A neighbour from another edge $e'$
would put $v$ in $C(e')$ as well. Thus $S$ is an efficient open
dominating set.
\end{proof}

\begin{lemma}\label{lem:legal-edges-atfree}
If $G$ is AT-free, then $J_G$ is AT-free.
\end{lemma}
\begin{proof}
Suppose $e_1,e_2,e_3$ form an asteroidal triple in $J_G$. Choose an
endpoint $a_i$ of each $e_i$. The sets $C(e_i)$ are disjoint and
$N_G[a_i]\subseteq C(e_i)$, so $a_1,a_2,a_3$ are distinct and pairwise
nonadjacent. Take a path in $J_G$ from $e_1$ to $e_2$ avoiding
$N_{J_G}[e_3]$. For each edge $h$ represented on that path, $G[C(h)]$
is connected because every vertex of $C(h)$ lies on $h$ or has a
neighbour on $h$. Consecutive cover sets on the path intersect.
Their union is therefore connected, contains $a_1$ and $a_2$, and
misses $C(e_3)$ and hence $N_G[a_3]$. This gives an $a_1$--$a_2$
path in $G$ avoiding $N_G[a_3]$. Applying the same argument to
the other two pairs gives an asteroidal triple in $G$.
\end{proof}

Together, these lemmas already give a polynomial algorithm. After
checking for isolated vertices, we can compare every pair of cover
sets in $O(m^2n)$ time and apply the $O(|V(J_G)|^4)$-time algorithm
of Broersma et al.~\cite{BroersmaKloksKratschMuller1999} for maximum
weight independent set on AT-free graphs. Since $|V(J_G)|\le m$ and
$n\le2m$ on a graph without isolated vertices, this takes $O(m^4)$ time.
The square of $G$ gives a faster way to recognize intersecting cover
sets and a stronger structural description of $J_G$.

\begin{lemma}\label{lem:legal-edges-cocomparability}
If the square $G^2$ is a cocomparability graph, then so is $J_G$.
In particular, this holds whenever $G$ is AT-free.
\end{lemma}
\begin{proof}
Recall that distinct vertices are adjacent in $G^2$ when their distance
in $G$ is at most two. For an edge $e=uv$ we have
$C(e)=N[u]\cup N[v]$. Thus $C(e)$ and $C(e')$ meet exactly when an
endpoint of $e$ is within distance two in $G$ of an endpoint of $e'$.
Equivalently, $e$ and $e'$ are disjoint with no edge of $G^2$ between
their endpoints exactly when they are nonadjacent in $J_G$. This is
the usual conflict relation for induced matchings in $G^2$, restricted
to legal edges of $G$~\cite{GolumbicLewenstein2000}.

To see the resulting order directly, take a partial order whose
incomparability graph is $G^2$. The endpoints of each legal edge
are incomparable. If $e,e'$ are nonadjacent in $J_G$, every endpoint
of $e$ is comparable to both endpoints of $e'$. A fixed endpoint of
$e$ must lie on the same side of both endpoints of $e'$, since those
two endpoints are incomparable. The two endpoints of $e$ must also
lie on the same side of $e'$, by the same argument. Write $e\prec e'$
when every endpoint of $e$ precedes every endpoint of $e'$.
This relation is transitive and compares exactly the nonadjacent pairs
of $J_G$. It follows that $J_G$ is cocomparability. Finally, Chang, Ho
and Ko~\cite{ChangHoKo2003} proved that the square of every AT-free
graph is cocomparability.
\end{proof}

\begin{algorithm}[htbp]
\caption{One color in open neighbourhoods of an AT-free graph}
\label{alg:atfree-one-open}
\KwIn{An AT-free graph $G$}
\KwOut{A valid partial coloring using at most one color, if one exists}
\If{$V(G)=\emptyset$}{\Return{the empty coloring}\;}
\If{$G$ has an isolated vertex}{\Return{no one-color solution}\;}
Compute the adjacency matrices of $G$ and $G^2$\;
\ForEach{$uv\in E(G)$ with $N(u)\cap N(v)=\emptyset$}{
  Create a vertex $e=uv$ of $J_G$ with weight $w(e)=\deg(u)+\deg(v)$\;
}
Join distinct $e,e'$ in $J_G$ when they share an endpoint or some endpoint
of $e$ is adjacent in $G^2$ to an endpoint of $e'$\;
Find a maximum-weight independent set $I$ in $J_G$\;
\If{$\sum_{e\in I}w(e)<n$}{\Return{no one-color solution}\;}
Color the endpoints of the edges of $I$ with color~1 and leave all other
vertices uncolored\;
\Return{the resulting coloring}\;
\end{algorithm}

\subsection{One color in closed neighbourhoods}

For closed neighbourhoods, $S$ gives a one-color solution precisely
when $|N[v]\cap S|=1$ for each $v$. This is the defining property of
an efficient dominating set. In particular, every isolated vertex
must belong to $S$.

\begin{theorem}\label{thm:one-color}
On AT-free graphs, one can decide whether one color suffices and
construct a coloring when one exists. This takes $O(n+\min\{m^2,n^3\})$ time
for open neighbourhoods and $O(\min\{nm+n^2,n^\omega\})$ time
for closed neighbourhoods, where $\omega$ is an admissible
matrix-multiplication exponent.
\end{theorem}
\begin{proof}
Consider Algorithm~\ref{alg:atfree-one-open}. Lemma~\ref{lem:legal-edges}
proves its correctness, since disjoint cover sets have total size at
most $n$. After checking for isolated vertices in $O(n+m)$ time, we
have $n\le2m$ whenever the graph is nonempty. Breadth-first search
from each vertex constructs the adjacency matrix of $G^2$ in
$O(n(n+m))$ time. Testing the $m$ edges for legality takes $O(nm)$
time. For a legal edge $uv$, the disjointness of $N(u)$ and $N(v)$
gives $w(uv)=\deg(u)+\deg(v)$. The four endpoint comparisons in
Lemma~\ref{lem:legal-edges-cocomparability} now determine each
adjacency of $J_G$ in constant time.

Put $q=|V(J_G)|\le m$. Since $J_G$ is cocomparability, we can form
its complement, find a transitive orientation, and find a maximum-weight
chain in that orientation in $O(q^2)$ time
\cite{McConnellSpinrad1999,Golumbic2004,BrandstadtFicurLeitertMilanic2015}.
A predecessor pointer for each vertex of the chain computation recovers
the independent set and hence the coloring. All steps after the initial
check take $O(m^2)$ time on a nonempty graph without isolated vertices.

For dense inputs we can avoid building $J_G$. An induced matching in $G^2$ is a set of disjoint edges with no edge joining the endpoints of different members. By Lemma~\ref{lem:legal-edges-cocomparability} and its proof, an independent set in $J_G$ is exactly an induced matching in $G^2$ that uses only legal edges of $G$. Give a legal edge $e$ weight $(n+1)|C(e)|$ and every other edge of $G^2$ weight one. The latter edges contribute at most $\lfloor n/2\rfloor$ to any matching. Consequently a matching of weight at least $n(n+1)$ exists if and only if its legal edges can cover all $n$ vertices. Discarding the other edges of such a matching leaves a solution of Lemma~\ref{lem:legal-edges}. Since $G^2$ is cocomparability, a maximum-weight induced matching can be found in $O(n|E(G^2)|)$ time~\cite{HabibMouatadid2017}. Including the construction of $G^2$ and the edge weights, this gives a second bound of $O(n^3)$. Choosing the algorithm with the smaller bound proves the open-neighbourhood assertion.

For closed neighbourhoods, the stated bound follows directly by
applying the efficient-domination algorithm of Brandst\"adt
et al.~\cite{BrandstadtFicurLeitertMilanic2015} and assigning color~1
to the set it returns.
\end{proof}

\section{Two-color hardness on cocomparability graphs}
\label{subsec:unified-hardness}

For an AT-free graph without isolated vertices, Theorem~\ref{thm:three-colors}
leaves one decision once a one-color solution has been ruled out. Do two
colors suffice? This question is
NP-hard for each neighbourhood convention, even when the input has
diameter three.

\begin{theorem}\label{thm:unified-hardness}
For each $\eta\in\{\ON,\CN\}$, deciding whether an AT-free graph $G$
satisfies $\chi^*_{\eta}(G)=2$ is NP-complete. The problem remains
NP-complete on connected cocomparability graphs of diameter three.
On this class it is NP-hard to distinguish optimum two from optimum
three. For \CFON, the hardness holds even when deleting one pendant
vertex leaves a co-bipartite graph.
\end{theorem}

The reductions use the same graph $Q$ to encode set membership.
The open-neighbourhood reduction uses $Q$ itself. In the closed
variant, a colored vertex can witness its own neighbourhood. We
replace vertices of $Q$ by copies of a fixed graph to recover the
same counting constraints.

\subsection{The common quotient graph}

We reduce from \textsc{Exact Cover by 3-Sets}
(\textsc{X3C})~\cite{GareyJohnson1979}. Given a universe
$U=\{e_1,\ldots,e_{3k}\}$ and a family $\mathcal S=\{S_1,\ldots,S_t\}$
of three-element subsets, the question is whether some subfamily
covers every element exactly once. Such a cover consists of $k$
sets. We may discard duplicate sets. We may also assume $k\ge2$ by
adjoining, as often as necessary, three fresh elements and a set
containing precisely those elements. Each added set belongs to every
exact cover of the enlarged instance.

For each $e_j$, introduce three element vertices
$A_j=\{a_j^1,a_j^2,a_j^3\}$ and three control vertices
$D_j=\{d_j^1,d_j^2,d_j^3\}$. Let $A=\bigcup_j A_j$ and
$D=\bigcup_j D_j$, so $|A|=|D|=9k$. Introduce a vertex $x_i$ for
each set $S_i$ and put $X=\{x_1,\ldots,x_t\}$. Add two further
vertices $u,z$ and write $B=D\cup X\cup\{u\}$.

In $Q$, both $A$ and $B$ induce cliques. Each control vertex $d_j^r$
is adjacent to every vertex of $A$ except $a_j^r$. The set vertex
$x_i$ is adjacent to the three vertices of $A_j$ precisely when
$e_j\in S_i$ and to none of them otherwise. The vertex $u$ has no
neighbour in $A$, and $z$ has $u$ as its only neighbour. This
specifies all edges of $Q$, which has $18k+t+2$ vertices and can
be constructed in polynomial time.
Figure~\ref{fig:cocomparability-X3C-reduction} shows the two cliques
and their adjacencies.

\begin{figure}[htbp]
	\centering
	\resizebox{0.95\linewidth}{!}{%
		\begin{tikzpicture}[
			x=1cm,
			y=1cm,
			font=\small,
			group/.style={
				draw,
				rounded corners=3pt,
				line width=.7pt
			},
			part/.style={
				draw,
				rounded corners=2pt,
				fill=gray!5,
				minimum height=9mm,
				align=center,
				inner sep=4pt
			},
			vertex/.style={
				circle,
				draw,
				fill=white,
				minimum size=7mm,
				inner sep=1pt
			},
			relation/.style={
				line width=.8pt
			},
			tag/.style={
				circle,
				draw,
				solid,
				fill=white,
				inner sep=1.5pt,
				font=\footnotesize\bfseries
			}
			]

			\draw[group] (0,0) rectangle (3.8,3.8);

			\node[font=\small\bfseries] at (1.9,4.18)
			{$A$ is a clique};

			\node[
			part,
			minimum width=3.25cm
			] (Aj) at (1.9,2.75)
			{$A_j=\{a_j^1,a_j^2,a_j^3\}$};

			\node[
			part,
			minimum width=3.25cm
			] (Arest) at (1.9,1.05)
			{$A\setminus A_j$};

			\draw[group] (7.1,0) rectangle (12.65,3.8);

			\node[font=\small\bfseries] at (9.875,4.18)
			{$B=D\cup X\cup\{u\}$ is a clique};

			\node[
			part,
			minimum width=2.55cm
			] (D) at (8.7,2.75)
			{$D=\{d_j^r\}$};

			\node[
			part,
			minimum width=2.55cm
			] (X) at (8.7,1.05)
			{$X=\{x_1,\ldots,x_t\}$};

			\node[vertex] (u) at (11.6,1.05) {$u$};

			\node[vertex] (z) at (14.2,1.05) {$z$};

			\draw[relation] (u)--(z);

			\node[
			align=center,
			font=\footnotesize
			] at (14.2,.05)
			{only neighbour\\of $z$ is $u$};

			\draw[relation]
			(3.8,2.75)
			--
			node[tag] {1}
			(D.west);

			\draw[relation,dashed]
			(3.8,1.05)
			--
			node[tag] {2}
			(X.west);

			\draw[relation,densely dotted]
			(u.south)
			--
			(11.6,-.55)
			--
			node[tag,pos=.60] {3}
			(1.9,-.55)
			--
			(1.9,0);

		\end{tikzpicture}%
	}

	\smallskip

	\begin{minipage}{.98\linewidth}
		\footnotesize

		\textbf{1.}
		Every $d_j^r$ is adjacent to all of $A$ except
		its paired vertex $a_j^r$.\par

		\textbf{2.}
		The set vertex $x_i$ is complete to $A_j$
		exactly when $e_j\in S_i$, and is anticomplete
		to $A_j$ otherwise.\par

		\textbf{3.}
		The vertex $u$ is anticomplete to $A$.
	\end{minipage}

	\caption{The quotient $Q$. The numbered lines describe the adjacencies
      between the two cliques. The edge $uz$ is the only edge incident with $z$.}
    \label{fig:cocomparability-X3C-reduction}
\end{figure}

\begin{lemma}[Structure of the quotient]\label{lem:quotient-structure}
The graph $Q$ is a connected cocomparability graph of diameter three,
and $Q-z$ is co-bipartite.
\end{lemma}

\begin{proof}
The two cliques $A$ and $B$ partition $V(Q-z)$. To see that $Q$ is
a cocomparability graph, orient each edge of $\overline Q$ between
$A$ and $B$ from $A$ to $B$, and direct every edge incident with $z$
towards $z$. Every directed two-edge path has the form $a\to b\to z$
with $a\in A$ and $b\in B\setminus\{u\}$. Since $a$ and $z$ are
nonadjacent in $Q$, the edge $a\to z$ is present in $\overline Q$.
The orientation is transitive.

A nonadjacent pair $a\in A$, $b\in B$ has a common neighbour in $D$.
Indeed, one may choose any control vertex other than $b$ and the one
paired with $a$. Thus all vertices of $A\cup B$ are within distance
two of each other. The vertex $z$ reaches every vertex of $B$ in at
most two steps through $u$. Every path from $z$ to $a\in A$ begins with
$zu$ and requires at least two further edges, since $u$ has no
neighbour in $A$. A control vertex adjacent to $a$ gives a path of
length three. Hence $Q$ is connected and has diameter three.
\end{proof}

\subsection{How a coloring determines an exact cover}
\label{subsec:shared-counting}

The leaf $z$ forces $u$ to be colored in every \CFON\ coloring of
$Q$. Once the color of $u$ is fixed, the control vertices severely
restrict where the two colors may appear. We state the argument
using only the vertices whose neighbourhoods it needs, so that we
can apply it again to the closed-neighbourhood reduction.

\begin{lemma}\label{lem:quotient-counting}
Suppose $f:V(Q)\to\{0,1,2\}$ satisfies $f(u)=1$, and every vertex
of $A\cup D\cup X$ sees some nonzero color exactly once in its open
neighbourhood. Then all vertices of $A\cup D$ are uncolored.
The colored vertices of $X$ all have color $2$, and their sets
form an exact cover of $U$. In particular, there are exactly $k$
such vertices.
\end{lemma}

\begin{proof}
Put $q=|A|=|D|=9k$ and let $K_c$ be the number of vertices of color
$c$ in $A\cup B$, for $c\in\{1,2\}$. For each pair $(a_j^r,d_j^r)$,
let $p_{j,r}^c$ count its endpoints of color $c$. The only members
of $A\cup B$ missed by $N_Q(d_j^r)$ are the two members of this pair.
Thus $d_j^r$ has exactly $K_c-p_{j,r}^c$ neighbours of color $c$.

First, some color occurs just once in $A\cup B$. To see this, consider
a color with $K_c\ne1$. If $K_c=2$, a control vertex sees this color
once only when its pair contains exactly one of the two occurrences.
Since the pairs are disjoint, there are at most two such controls. If
$K_c=3$, the pair must contain two occurrences, which can happen for
at most one control. If $K_c=0$ or $K_c\ge4$, no control vertex can
use the color. Unless $K_1=1$ or $K_2=1$, the two colors together
can therefore serve at most four of the $q\ge18$ control vertices.

We next rule out $K_2=1$. Suppose first that the unique vertex of
color $2$ in $A\cup B$ belongs to a pair $(a_j^r,d_j^r)$. Neither
member of the pair sees color $2$, so $a_j^r$ needs a neighbour
of color $1$. But $N_Q(a_j^r)\subseteq N_Q(d_j^r)\setminus\{u\}$.
The control vertex would see both that neighbour and $u$ in color $1$,
a contradiction.

The other possibility is that the sole color-$2$ vertex in $A\cup B$
is $x_i$. It needs a color-$1$ neighbour and already sees $u$. Thus
no vertex of $D\cup X$ has color $1$, and the only element vertices
that can have color $1$ belong to $Z=\bigcup_{e_j\notin S_i} A_j$.
This clique has $9(k-1)\ge9$ vertices. Its vertices see neither $u$
nor $x_i$, so their only possible witnesses are the color-$1$
vertices in $Z$. There must be at least one such vertex. A colored
vertex of $Z$ needs exactly one other colored vertex, forcing exactly
two in total. Every remaining vertex of $Z$ then sees both. This
contradiction proves $K_2\ne1$.

It follows that $K_1=1$, with $u$ the unique vertex of color $1$
in $A\cup B$. Every element vertex must see color $2$ exactly once.
Let $\rho$ be the number of vertices of color $2$ in $A\cup D$,
let $\xi$ be their number in $X$, and let $t_j$ count the colored set
vertices whose sets contain $e_j$. The number of color-$2$ neighbours
of $a_j^r$ is $\rho-p_{j,r}^2+t_j$, so this expression equals one
for every $j,r$. On summing these $q$ equations, we obtain
\[
(q-1)\rho+9\xi=q .
\]
Indeed, the pairs partition $A\cup D$, and each colored set vertex
is counted for three copies of each of its three elements.
If $\rho\ge2$, then $(q-1)\rho>q$. If $\rho=1$, then $9\xi=1$.
Hence $\rho=0$, so $A\cup D$ is uncolored. The individual equations
now give $t_j=1$ for every $j$, and the sum gives $\xi=q/9=k$.
The corresponding sets form the required exact cover.
\end{proof}

\subsection{A module for the closed-neighbourhood reduction}

The quotient $Q$ admits a closed-neighbourhood two-coloring for every
instance of \textsc{X3C}. Color any vertex of $A$ with color~$1$ and
color $u$ with color~$2$. Each vertex of $A$ sees color~$1$ exactly
once in its closed neighbourhood, and every vertex of $B\cup\{z\}$
sees color~$2$ exactly once. To recover the exact-cover condition, we
replace each vertex of $Q$ other than $u$ by a copy of the following graph.

Let $F$ have three cliques $L=\{\ell_1,\ell_2,\ell_3\}$,
$R=\{r_1,r_2,r_3\}$, and $W=\{w_{ij}:1\le i,j\le3\}$.
There are no edges between $L$ and $R$. Outside $W$, the neighbours
of $w_{ij}$ are $\ell_i$ and $r_j$. Replace each $v\in V(F)$ by two
nonadjacent vertices $P_v=\{v^0,v^1\}$, and join all of $P_v$ to
all of $P_w$ precisely when $vw\in E(F)$. Write $H=F[\overline{K_2}]$
for the resulting graph on $30$ vertices. The two vertices of each
$P_v$ are false twins, meaning that they have the same open neighbourhood.

\begin{lemma}\label{lem:closed-base-structure}
The graphs $F$ and $H$ are cocomparability graphs of diameter two.
The domination number of $F$ is three. For every $v\in V(F)$, the
graph $F-N_F[v]$ is nonempty and has no isolated vertex.
\end{lemma}

\begin{proof}
Orient the edges of $\overline F$ from $L$ to $W$, from $W$ to $R$,
and from $L$ to $R$. Every directed path of length two starts in $L$
and ends in $R$. Its endpoints are joined in the required direction
because $L$ and $R$ are anticomplete in $F$. The orientation is
therefore transitive. In the resulting partial order, replace every
element $v$ by a chain $v^0<v^1$ and retain all comparisons between
distinct chains. Its incomparability graph is $H$.

In $F$, the vertices $\ell_i$ and $r_j$ have common neighbour $w_{ij}$.
When $i\ne p$, the vertex $\ell_p$ is a common neighbour of $\ell_i$
and $w_{pq}$. The same argument applies to a nonadjacent pair from
$R$ and $W$. This accounts for every nonedge, so $F$ has diameter
two. Each of these paths lifts to $H$, and two vertices of the same
pair have a common neighbour since $F$ has no isolated vertex.

The vertices $w_{11},w_{22},w_{33}$ dominate $F$ since they meet
every row and column. To see that no two vertices dominate $F$,
consider a pair containing no vertex of $W$. Two vertices in $L$
miss all of $R$, two in $R$ miss all of $L$, and $\ell_i,r_j$ miss
$w_{pq}$ whenever $p\ne i$ and $q\ne j$. Two vertices of $W$ miss
some vertex of $L$. A pair from $L$ and $W$ misses two vertices of
$R$, and a pair from $R$ and $W$ misses two vertices of $L$.

Finally, removing $N_F[w_{ij}]$ leaves two disjoint edges on
$L\setminus\{\ell_i\}$ and $R\setminus\{r_j\}$. Removing
$N_F[\ell_i]$ leaves the clique $R$ and the clique formed by the six
vertices $w_{pq}$ with $p\ne i$, together with the edges between them.
The case $v=r_j$ follows by symmetry.
\end{proof}

Suppose that $H$ occurs as a module in a larger graph, so every vertex
outside the copy is adjacent to all or none of it. Let $a$ and $b$ be
the numbers of vertices of colors $1$ and $2$, respectively, among its
external neighbours. Every vertex in the copy receives the same
external contribution $(a,b)$.

\begin{lemma}\label{lem:closed-locking}
Suppose that each vertex of the copy sees color~$1$ or color~$2$
exactly once in its closed neighbourhood.
\begin{enumerate}
\item If $a=b=0$, each color occurs on at least two vertices of the copy.
\item If $(a,b)\ne(0,0)$, then $a=1$ or $b=1$, and at most one
color occurs inside the copy. An internal vertex of color~$1$ requires
$b=1$, and an internal vertex of color~$2$ requires $a=1$.
\end{enumerate}
\end{lemma}

\begin{proof}
First observe that $H$ has no efficient dominating set. Any two
vertices of $H$ belong to a common closed neighbourhood because $H$
has diameter two. A single vertex misses its false twin. Thus one
color alone cannot satisfy the copy when $a=b=0$.

Suppose first that $a=b=0$ and that $x\in P_v$ is the only vertex
of color~$1$. Let $x'$ be its false twin. For each $w\notin N_F[v]$,
both vertices of $P_w$ must see color~$2$ exactly once. They have
the same neighbours outside $P_w$ and each sees only itself inside
$P_w$. Consequently, either both have color~$2$ or both are uncolored.
In the first case choose a neighbour $w'$ of $w$ in $F-N_F[v]$,
which exists by Lemma~\ref{lem:closed-base-structure}. Each vertex of
$P_{w'}$ would see both vertices of color~$2$ in $P_w$ and no vertex
of color~$1$. Hence every such $P_w$ is uncolored.

It follows that every vertex of color~$2$ lies in $N_H[x']$. Since
$x'$ does not see $x$, it must see exactly one vertex of color~$2$.
There are then just two colored vertices in $H$. They dominate $H$,
and their projections dominate $F$. A base vertex missed by both
projections would give an undominated pair in $H$. This contradicts
Lemma~\ref{lem:closed-base-structure}. Interchanging the colors proves
the first assertion.

Now suppose that $(a,b)\ne(0,0)$. If both external counts are at
least two, neither color can witness any vertex. If one is at least
two and the other is zero, the vertices of the latter color must form
an efficient dominating set in $H$. Thus at least one external count
is one. By symmetry, it remains to consider $a=1$.

If $b=0$, suppose that an internal vertex $x$ has color~$1$. It
already sees color~$1$ twice, so it must have exactly one neighbour
$y$ of color~$2$. The vertex $y$ also sees color~$1$ twice and must
use its own color as a witness. It therefore has no neighbour of
color~$2$. Its false twin $y'$ shares all of its open neighbours,
including $x$. Hence $y'$ can satisfy its own condition only by taking
color~$2$ itself. But $x$ is adjacent to both $y$ and $y'$, a
contradiction. If $b=1$, any two internal vertices of different colors
belong to a common closed neighbourhood of $H$. That neighbourhood,
with its two external contributions, would see each color at least
twice. Finally, if $b\ge2$, an internal vertex of color~$1$ would
itself see both colors at least twice. These cases give all the stated
restrictions.
\end{proof}

For the reduction we also record which internal counts can actually
occur. Let $r$ and $s$ count the vertices of colors $1$ and $2$
inside the copy. Write $\widehat t=\min\{t,2\}$ for each of the four
counts $a,b,r,s$.

\begin{lemma}\label{lem:closed-boundary-sufficiency}
For each external pair $(\widehat a,\widehat b)$,
Table~\ref{tab:closed-module-boundary} gives exactly the internal
pairs $(\widehat r,\widehat s)$ that satisfy every vertex of the copy.
\end{lemma}

\begin{table}[htbp]
\centering
\caption{Possible internal color counts in the module $H$.
An entry of $2$ in a pair means at least two.}
\label{tab:closed-module-boundary}
\begin{tabular}{@{}cl@{}}
\toprule
External pair $(\widehat a,\widehat b)$ & Internal pairs $(\widehat r,\widehat s)$ \\
\midrule
$(0,0)$ & $(2,2)$ \\
$(0,1)$ & $(0,0),(1,0),(2,0)$ \\
$(0,2)$ & None \\
$(1,0)$ & $(0,0),(0,1),(0,2)$ \\
$(1,1)$ & $(0,0),(1,0),(2,0),(0,1),(0,2)$ \\
$(1,2)$ & $(0,0),(0,1),(0,2)$ \\
$(2,0)$ & None \\
$(2,1)$ & $(0,0),(1,0),(2,0)$ \\
$(2,2)$ & None \\
\bottomrule
\end{tabular}
\end{table}

\begin{proof}
Lemma~\ref{lem:closed-locking} excludes all pairs omitted from the
table. In every feasible row with a nonzero external contribution,
leaving the module uncolored preserves a unique external witness.
To realize a listed nonempty color class, give one or two internal
vertices the indicated color. The other color still occurs exactly
once externally and witnesses every vertex of the copy.

For $(a,b)=(0,0)$, give color~$1$ to $\ell_1^0,\ell_2^0,\ell_3^0$
and color~$2$ to $w_{11}^0,w_{22}^0,w_{33}^0$. Leave the remaining
vertices uncolored. The unique color-$2$ vertex seen from
$P_{\ell_i}$ is $w_{ii}^0$, and the one seen from $P_{r_j}$ is
$w_{jj}^0$. From $P_{w_{ij}}$, the only vertex of color~$1$ seen is
$\ell_i^0$. This realizes the internal pair $(2,2)$ after truncation.
\end{proof}

The nonzero-external case of Lemma~\ref{lem:closed-locking} uses
only diameter two, the presence of a false twin for every vertex,
and the absence of an efficient dominating set. The domination number
of $F$ and the structure of $F-N_F[v]$ enter the proof when the copy
has no colored external neighbour.

\subsection{The two reduction graphs}

\begin{figure}[tbp]
	\centering

	\resizebox{0.95\linewidth}{!}{%
		\begin{tikzpicture}[
			x=1cm,
			y=1cm,
			font=\small,
			vertex/.style={
				circle,
				draw,
				fill=white,
				minimum size=7mm,
				inner sep=1pt
			},
			module/.style={
				draw,
				rounded corners=3pt,
				fill=gray!5,
				minimum width=1.55cm,
				minimum height=9mm,
				align=center,
				inner sep=3pt
			},
			joinrelation/.style={
				double,
				double distance=1.2pt,
				line width=.65pt
			},
			transitionarrow/.style={
				-{Stealth[length=2.3mm]},
				line width=.7pt
			}
			]

			\node[
			anchor=west,
			font=\small\bfseries
			] at (0,5.6)
			{(a) A fixed substitution graph};

			\node[
			module,
			minimum width=3.3cm,
			minimum height=1.05cm
			] (F) at (2.1,4.55)
			{$F$: three cliques $L,W,R$\\
				$|L|=|R|=3$, $|W|=9$};

			\node[
			module,
			minimum width=4.15cm,
			minimum height=1.05cm
			] (H) at (11.2,4.55)
			{$H=F[\overline{K_2}]$\\
				$30$ vertices in $15$ false-twin pairs};

			\draw[transitionarrow]
			(F.east)--(H.west);

			\node[
			align=center,
			font=\footnotesize,
			fill=white,
			inner sep=2pt
			] at (6.55,4.55)
			{replace each vertex\\
				by an independent pair};

			\node[
			anchor=west,
			align=left,
			font=\footnotesize
			] at (.45,3.45)
			{$L$ and $R$ are anticomplete. Outside $W$, each
				$w_{ij}$ sees only $\ell_i$ and $r_j$.};

			\node[
			anchor=west,
			font=\small\bfseries
			] at (0,2.45)
			{(b) Each relation in $Q$ determines a relation in
				$G_{\mathrm{CN}}$};

			\node[
			anchor=west,
			font=\footnotesize
			] at (.45,1.75)
			{Quotient $Q$};

			\node[
			anchor=west,
			font=\footnotesize
			] at (8.65,1.75)
			{Substituted graph $G_{\mathrm{CN}}$};

			\node[vertex] (v) at (1,1) {$v$};
			\node[vertex] (w) at (4.4,1) {$w$};

			\draw[line width=.8pt]
			(v)--(w);

			\draw[transitionarrow]
			(5.45,1)--(7.45,1);

			\node[module] (Hv) at (9.1,1)
			{$H_v$};

			\node[module] (Hw) at (13,1)
			{$H_w$};

			\draw[joinrelation]
			(Hv)--(Hw);

			\node[
			font=\footnotesize,
			fill=white,
			inner sep=2pt
			] at (11.05,1)
			{complete join};

			\node[vertex] (s) at (1,-.55)
			{$s$};

			\node[vertex] (t) at (4.4,-.55)
			{$t$};

			\node[
			font=\footnotesize
			] at (2.7,-.55)
			{no edge};

			\draw[transitionarrow]
			(5.45,-.55)--(7.45,-.55);

			\node[module] (Hs) at (9.1,-.55)
			{$H_s$};

			\node[module] (Ht) at (13,-.55)
			{$H_t$};

			\node[
			font=\footnotesize
			] at (11.05,-.55)
			{no edges};

			\node[vertex] (u) at (1,-2.1)
			{$u$};

			\node[vertex] (z) at (4.4,-2.1)
			{$z$};

			\draw[line width=.8pt]
			(u)--(z);

			\draw[transitionarrow]
			(5.45,-2.1)--(7.45,-2.1);

			\node[vertex] (ug) at (9.1,-2.1)
			{$u$};

			\node[module] (Hz) at (13,-2.1)
			{$H_z$};

			\draw[joinrelation]
			(ug)--(Hz);

			\node[
			font=\footnotesize,
			fill=white,
			inner sep=2pt
			] at (11.05,-2.1)
			{complete join};

			\node[
			font=\footnotesize,
			align=center
			] at (9.1,-3.05)
			{unchanged\\
				singleton};

			\node[
			font=\footnotesize,
			align=center
			] at (13,-3.05)
			{every vertex has\\
				external neighbourhood $\{u\}$};

		\end{tikzpicture}%
	}
    \caption{Construction of $G_{\CN}$. In (a), each vertex of $F$
    gives a pair of false twins in $H$. In (b), the edges of $Q$
    specify which parts are joined completely. The part at $u$
    consists of a single vertex.}
    \label{fig:closed-substitution}
\end{figure}
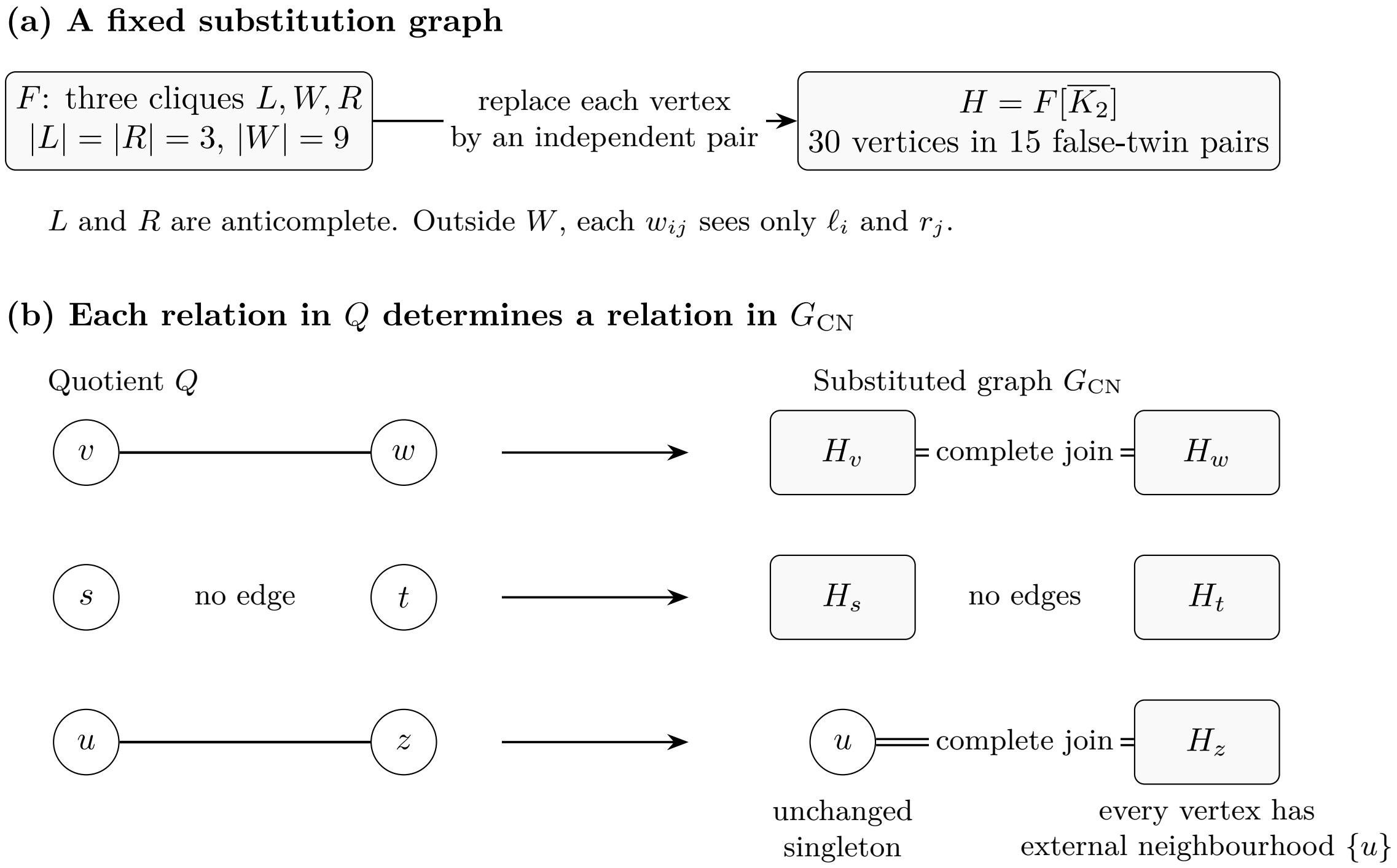

For the open variant, let $G_{\ON}=Q$. To form $G_{\CN}$, keep $u$
as a single vertex and replace every $v\in V(Q)\setminus\{u\}$ by a
copy $H_v$ of $H$. Join two distinct parts completely if their quotient
vertices are adjacent in $Q$. All other pairs of parts are anticomplete.
In particular, $u$ is the only external neighbour of $H_z$, and $u$ has
no neighbour in any element copy. Figure~\ref{fig:closed-substitution}
illustrates the construction. Since $H$ has $30$ vertices,
$G_{\CN}$ has $30(18k+t+1)+1=540k+30t+31$ vertices. Both constructions
take polynomial time.

\begin{lemma}[Structure of the reduction graphs]
    \label{lem:reduction-graphs-structure}
    Both $G_{\ON}$ and $G_{\CN}$ are connected cocomparability graphs
    of diameter three. Moreover, $G_{\ON}-z$ is co-bipartite.
\end{lemma}

\begin{proof}
Lemma~\ref{lem:quotient-structure} gives the claims for $G_{\ON}=Q$.
For $G_{\CN}$, take a partial order whose incomparability graph is
$Q$. Replace each element $v\ne u$ by a partial order whose
incomparability graph is $H$, which exists by
Lemma~\ref{lem:closed-base-structure}. Keep the order within each
part. For vertices in different parts, use the order of their quotient
vertices. This is a partial order, and two vertices in different parts
are incomparable exactly when their quotient vertices are adjacent
in $Q$. Its incomparability graph is therefore $G_{\CN}$.

For vertices in different parts, the distance equals the distance
between their quotient vertices. Indeed, a shortest quotient path
lifts to a path between the specified endpoints by choosing one vertex
in each intermediate part. Conversely, projecting a path to $Q$ and
deleting consecutive repetitions gives a quotient walk of at most
the same length. Two vertices within a single part have distance at
most two by Lemma~\ref{lem:closed-base-structure}. It follows that
$G_{\CN}$ is connected and has diameter three. For example, any vertex
of $H_z$ is at distance three from any vertex in an element copy.
\end{proof}

The next lemma explains how a closed-neighbourhood coloring of
$G_{\CN}$ gives open-neighbourhood witnesses on the quotient. The
exception is $u$, which can use its own color in its closed
neighbourhood.

\begin{lemma}
    \label{lem:closed-normalisation-unified}
    Any CFCN$^*$ coloring of $G_{\CN}$ with values in $\{0,1,2\}$
    can be changed, by uncoloring vertices, to one in which $u$
    is colored and each $H_v$ contains at most one colored vertex.
    Assign $v$ the color of this vertex, or $0$ if $H_v$ is uncolored,
    and retain the color of $u$. In the resulting coloring of $Q$,
    every $v\ne u$ has a color occurring exactly once in $N_Q(v)$.
\end{lemma}

\begin{proof}
Every copy $H_v$ has a colored external neighbour. Otherwise
Lemma~\ref{lem:closed-locking} forces it to contain at least two
vertices of each color. Since $v$ has a neighbour in $Q$, some vertex
outside $H_v$ sees all of $H_v$ and hence both colors at least twice,
a contradiction. In particular, $u$ is colored, since it is the only
external neighbour of $H_z$.

Lemma~\ref{lem:closed-locking} now shows that each copy contains
vertices of at most one color. Suppose a copy contains two or more
vertices of color $1$. Keep one and uncolor the rest. Every vertex
of this copy has the same unique external witness of color $2$, so its
condition still holds. Every vertex in an adjacent part previously
saw at least two occurrences of color $1$ and therefore already had
a witness of color $2$. It keeps that witness. Other vertices see
none of the changed vertices. The same argument applies to a copy
with two or more vertices of color $2$. Each step preserves validity,
so we can repeat it until each copy contains at most one colored vertex.

In this coloring every copy still has a colored external neighbour,
and the locking lemma gives an external color that occurs exactly once.
Each adjacent part contributes the color of at most one vertex. After
projection, the same color thus occurs exactly once in $N_Q(v)$ for
each $v\ne u$.
\end{proof}

\subsection{Correctness of the reductions}

\begin{lemma}
    \label{lem:reduction-not-one}
    The graphs $G_{\ON}$ and $G_{\CN}$ each require at least two
    colors for their respective neighbourhood conventions.
\end{lemma}

\begin{proof}
Suppose that only color $1$ is used. For $G_{\ON}$, the leaf $z$
forces $u$ to have color $1$. For $G_{\CN}$, apply
Lemma~\ref{lem:closed-normalisation-unified} and project to $Q$.
This operation only removes colors, so $u$ again has color $1$ and
color $2$ is unused. In either case, each vertex of $A\cup D\cup X$
has a witness in its open neighbourhood in $Q$.
Lemma~\ref{lem:quotient-counting} then requires exactly $k\ge2$
set vertices of color $2$, a contradiction.
\end{proof}

\begin{lemma}
    \label{lem:unified-hardness-forward}
    If the \textup{\textsc{X3C}} instance has an exact cover, then
    $\chi^*_{\ON}(G_{\ON})=\chi^*_{\CN}(G_{\CN})=2$.
\end{lemma}

\begin{proof}
Let $\mathcal C$ be an exact cover. In $G_{\ON}$, give $u$ and $z$
color $1$, and give $x_i$ color $2$ for each $S_i\in\mathcal C$.
Leave all other vertices uncolored. The vertices $u$ and $z$
witness each other, and every vertex in $D\cup X$ sees $u$ as its
unique color-$1$ neighbour. Each element vertex $a_j^r$ sees precisely
one color-$2$ vertex, since exactly one member of $\mathcal C$
contains $e_j$.

In $G_{\CN}$, give $u$ color $1$ and choose one vertex of color $2$
in each $H_{x_i}$ with $S_i\in\mathcal C$. Leave all remaining
vertices uncolored, including $H_z$. Each vertex in a copy indexed
by $D\cup X\cup\{z\}$ sees $u$, the only color-$1$ vertex. Each
vertex in an element copy sees exactly one color-$2$ vertex, and $u$
itself witnesses its closed neighbourhood. The two colorings give
the upper bounds, and Lemma~\ref{lem:reduction-not-one} gives equality.
\end{proof}

\begin{lemma}
    \label{lem:unified-hardness-reverse}
    If either reduction graph admits a coloring with at most two colors
    for its corresponding neighbourhood convention, then the
    \textup{\textsc{X3C}} instance has an exact cover.
\end{lemma}

\begin{proof}
In the open variant, the leaf $z$ forces $u$ to be colored. In the
closed variant, Lemma~\ref{lem:closed-normalisation-unified} gives
a projected coloring in which $u$ is colored. Name its color $1$.
In both cases, every vertex of $A\cup D\cup X$ has a witness in
its open neighbourhood in $Q$. By Lemma~\ref{lem:quotient-counting},
the sets represented by the color-$2$ vertices of $X$ form an exact
cover.
\end{proof}

\begin{lemma}
    \label{lem:reduction-three-colors}
    Every reduction graph admits a coloring with at most three colors
    for its corresponding neighbourhood convention.
\end{lemma}

\begin{proof}
Choose distinct control vertices $d,d'\in D$. In $G_{\ON}$, give
$u,z$ color $1$, give $d$ color $2$ and $d'$ color $3$, and leave
all other vertices uncolored. The vertices $u,z$ witness each other,
and every vertex of $D\cup X$ sees $u$ as its only color-$1$
neighbour. Each element vertex misses only its paired control
vertex, so it sees at least one of $d,d'$. Each of their colors
occurs only once in the graph.

For $G_{\CN}$, give $u$ color $1$, one vertex of $H_d$ color $2$,
and one vertex of $H_{d'}$ color $3$. All other vertices remain
uncolored. The color of $u$ witnesses its own closed neighbourhood and
those of every vertex in the copies indexed by $D\cup X\cup\{z\}$.
Every vertex in an element copy sees at least one of the two uniquely
colored control vertices.
\end{proof}

\begin{proof}[Proof of Theorem~\ref{thm:unified-hardness}]
We first establish membership in NP, since the decision question asks
whether the optimum equals two. The empty graph has optimum zero, and
an isolated vertex precludes an open-neighbourhood coloring. After
handling these cases, apply Theorem~\ref{thm:one-color} to reject
inputs admitting a one-color solution. On the remaining inputs a
certificate is a map $f:V(G)\to\{0,1,2\}$. Accumulating the two color
counts over adjacency lists and including the vertex itself for the
closed variant verifies the certificate in $O(|V(G)|+|E(G)|)$ time.

Lemma~\ref{lem:reduction-graphs-structure} places both reductions
in the class of connected cocomparability graphs of diameter three.
In the open reduction, deleting the pendant vertex $z$ leaves a
co-bipartite graph. By Lemmas~\ref{lem:unified-hardness-forward}
and~\ref{lem:unified-hardness-reverse}, an exact cover exists
precisely when the corresponding optimum is two. If there is no
exact cover, two colors do not suffice, and
Lemma~\ref{lem:reduction-three-colors} gives a coloring with three.
This proves the gap and NP-completeness on the stated subclass.
Since cocomparability graphs are AT-free, NP-completeness also
holds on AT-free graphs.
\end{proof}

\section{A dynamic program for permutation graphs}
\label{sec:unified-permutation}

For fixed $k$, polynomial-time solvability of both variants on permutation
graphs follows from the results of Belmonte and Vatshelle~\cite{BelmonteVatshelle2013}
and Gonzalez and Mann~\cite{GonzalezMann2024}. Indeed, the graphs admit
decompositions of bounded mim-width, and the local test uses only the label
of the vertex and the number of neighbours of each nonzero color, truncated
at two. Label $0$ represents an uncolored vertex and never serves as a
witness. We give a direct algorithm in which the state and the running time
can be read from a permutation representation.

Order the vertices $v_1,\ldots,v_n$ by their endpoints on the top line,
and let $b(v)$ be the rank of the bottom endpoint of $v$. At step $i$,
the prefix is $A_i=\{v_1,\ldots,v_i\}$ and the suffix is
$B_i=V(G)\setminus A_i$. For $x\in A_i$ and $y\in B_i$, the segments
cross exactly when $b(x)>b(y)$. Thus the neighbours of $y$ in the prefix
are precisely the vertices with bottom rank greater than $b(y)$. The
neighbours of $x$ in the suffix are those below its threshold.

\subsection{The information retained at a cut}

For each nonzero color $c$, let $L_c=(\lambda_c^1,\lambda_c^2)$ be the two
largest bottom ranks of color $c$ in $A_i$, in decreasing order. Fill any
missing entry with $-\infty$. In $B_i$, keep the two smallest ranks of
color $c$ as $R_c=(\rho_c^1,\rho_c^2)$, in increasing order, filling
missing entries with $+\infty$. Write $L=(L_1,\ldots,L_k)$ and
$R=(R_1,\ldots,R_k)$. For a rank $p$, put
\[
  \ell_c(L,p)=\mathbf{1}[\lambda_c^1>p]+\mathbf{1}[\lambda_c^2>p],
  \qquad
  r_c(R,p)=\mathbf{1}[\rho_c^1<p]+\mathbf{1}[\rho_c^2<p].
\]

\begin{lemma}\label{lem:unified-boundary}
For a coloring of $A_i$ with summary $L$, the number of neighbours of
color $c$ that $y\in B_i$ has in $A_i$, truncated at two, is
$\ell_c(L,b(y))$. For a coloring of $B_i$ with summary $R$, the
corresponding count for $x\in A_i$ is $r_c(R,b(x))$.
\end{lemma}
\begin{proof}
If at least two prefix ranks of color $c$ exceed $b(y)$, the two largest
such ranks both exceed it. If exactly one does, it is the largest, and
the second entry in $L_c$ lies below the threshold. If there are none,
neither entry contributes. These are all possibilities for the truncated
count. Interchanging largest with smallest and reversing the inequality
gives the assertion for $x$.
\end{proof}

Write $\mathcal L_i$ and $\mathcal R_i$ for the sets of summaries that
occur on the two sides of the cut. It is easy to recognize a member of
$\mathcal L_i$. The finite entries of each pair must occur first, in
strictly decreasing order, all finite ranks must belong to $A_i$, and
each must occur only once in the tuple. These conditions suffice because
we can color just the vertices listed. The same test, in increasing
order, recognizes a member of $\mathcal R_i$.

Fix $\varepsilon\in\{0,1\}$, with $N_0(x)=N(x)$ and $N_1(x)=N[x]$.
An entry $D_i(L,R)$ is true if there is a coloring $f$ of $A_i$ with
summary $L$ such that, for each $x\in A_i$, some color $c\in\{1,\ldots,k\}$
satisfies
\begin{equation}
\label{eq:perm-invariant}
  \tau\bigl(\lvert N_\varepsilon(x)\cap A_i\cap f^{-1}(c)\rvert
              +r_c(R,b(x))\bigr)=1 .
\end{equation}
Here $\tau(t)=\min\{2,t\}$. The prefix coloring supplies the first term.
The second term is the contribution from any suffix coloring with summary
$R$, by Lemma~\ref{lem:unified-boundary}. A true entry therefore certifies
that the processed vertices are satisfied for every such choice of suffix.
The suffix vertices themselves will be tested as they enter the prefix.

\subsection{Adding one vertex}

For a nonzero label $a$, let $\operatorname{InsL}(L,a,p)$ insert rank
$p$ into $L_a$ and keep the largest two entries. Define
$\operatorname{InsR}(R,a,p)$ in the same way using the smallest two
entries. The remaining pairs stay the same. With $a=0$, each operation
returns its original tuple.

Let $v=v_{i+1}$ and $p=b(v)$. Choose a prefix summary
$L\in\mathcal L_i$, a summary $R'\in\mathcal R_{i+1}$ for the suffix
after $v$, and a label $a$ for $v$. These choices determine the old
suffix summary $R=\operatorname{InsR}(R',a,p)$ and the new prefix
summary $L'=\operatorname{InsL}(L,a,p)$. The algorithm starts with
$R'$ because inserting one rank determines $R$ uniquely. Deleting the
smallest rank from $R$ could expose a third rank that was never stored.

If $D_i(L,R)$ is true, set $D_{i+1}(L',R')$ to true whenever some
$c\in\{1,\ldots,k\}$ satisfies
\begin{equation}
  \label{eq:perm-current}
  \ell_c(L,p)+r_c(R',p)+\varepsilon\mathbf{1}[a=c]=1 .
\end{equation}
The first two terms count neighbours of $v$ on either side. Truncating
each count at two preserves the test for a sum of one. The last term
counts $v$ itself in a closed neighbourhood.

For example, take bottom ranks $(4,1,5,2,3)$ in top order and labels
$(1,0,2,1,2)$. When $v_4$ enters the prefix, its bottom rank is $2$.
The prefix contains one neighbour of each color, at ranks $4$ and $5$,
and the remaining suffix contributes neither color. Both colors witness
$v_4$ in its open neighbourhood. In its closed neighbourhood, $v_4$
supplies a second occurrence of color~1, leaving color~2 as its witness.

\begin{lemma}\label{lem:unified-transfer}
Let $f'$ extend a coloring $f$ of $A_i$ by giving $v_{i+1}$ label $a$.
If $R=\operatorname{InsR}(R',a,b(v_{i+1}))$, then every $x\in A_i$
has the same truncated count for each color under $(f,R)$ and $(f',R')$.
\end{lemma}
\begin{proof}
Fix $x$ and $c$. Write $t=\lvert N_\varepsilon(x)\cap A_i\cap
f^{-1}(c)\rvert$ and let $\delta=\mathbf{1}[a=c\text{ and }b(v_{i+1})<b(x)]$.
The new vertex adds $\delta$ to the prefix count. If we extend any
realization of $R'$ by giving $v_{i+1}$ label $a$, its summary is $R$.
Lemma~\ref{lem:unified-boundary} then gives
$r_c(R,b(x))=\tau(r_c(R',b(x))+\delta)$.
Since $\tau(t+\tau(s))=\tau(t+s)$ for all nonnegative integers $s,t$,
the counts before and after the step both equal
$\tau(t+\delta+r_c(R',b(x)))$.
\end{proof}

Let $L^\emptyset$ and $R^\emptyset$ denote the summaries with all
entries missing. Algorithm~\ref{alg:unified-permutation-fixed} initializes
the empty prefix and stores a predecessor and a vertex label whenever
it first reaches a state.

\begin{algorithm}[htbp]
\DontPrintSemicolon
\caption{Partial conflict-free coloring from a permutation representation}
\label{alg:unified-permutation-fixed}
\KwIn{Top order $v_1,\ldots,v_n$, bottom ranks $b$, a fixed $k\ge 1$,
and $\varepsilon\in\{0,1\}$.}
\KwOut{A valid coloring for $N_\varepsilon$ using at most $k$ colors, or \textup{\textsc{Reject}}.}
Generate $\mathcal L_i$ and $\mathcal R_i$ as their cuts are reached\;
Initialize all $D_i(L,R)$ to false\;
\ForEach{$R\in\mathcal R_0$}{$D_0(L^\emptyset,R)\gets\mathrm{true}$\;}
\For{$i\gets0$ \KwTo $n-1$}{
  $p\gets b(v_{i+1})$\;
  \ForEach{$(L,R',a)\in\mathcal L_i\times\mathcal R_{i+1}\times\{0,\ldots,k\}$}{
    $R\gets\operatorname{InsR}(R',a,p)$\;
    \If{$D_i(L,R)$ and some $c\in\{1,\ldots,k\}$ satisfies~\eqref{eq:perm-current}}{
      $L'\gets\operatorname{InsL}(L,a,p)$\;
      \If{$D_{i+1}(L',R')$ is false}{
        $D_{i+1}(L',R')\gets\mathrm{true}$\;
        $\operatorname{Pred}_{i+1}(L',R')\gets(L,R,a)$\;
      }
    }
  }
}
\If{no $L$ satisfies $D_n(L,R^\emptyset)$}{\Return{\textup{\textsc{Reject}}}\;}
Choose such an $L$ and set $(L_n,R_n)\gets(L,R^\emptyset)$\;
\For{$j\gets n,n-1,\ldots,1$}{
  $(L_{j-1},R_{j-1},f(v_j))\gets\operatorname{Pred}_j(L_j,R_j)$\;
}
\Return{$f$}\;
\end{algorithm}

\begin{lemma}\label{lem:unified-dp-invariant}
Algorithm~\ref{alg:unified-permutation-fixed} computes exactly the entries
specified by~\eqref{eq:perm-invariant}. It accepts precisely when a valid
coloring with at most $k$ nonzero colors exists.
\end{lemma}
\begin{proof}
At layer zero the prefix is empty, so $D_0(L^\emptyset,R)$ is true for
every $R\in\mathcal R_0$. Assume the assertion holds at layer $i$.

Suppose first that the algorithm reaches $(L',R')$ at layer $i+1$ from
$(L,R)$ with label $a$. By induction, some prefix coloring $f$ realizes
$L$ and satisfies~\eqref{eq:perm-invariant} for $R$. Giving $v_{i+1}$
label $a$ extends $f$ to a coloring with summary $L'$.
Lemma~\ref{lem:unified-transfer} preserves all counts used at the older
vertices. By Lemma~\ref{lem:unified-boundary}, condition~\eqref{eq:perm-current}
gives a witness color at $v_{i+1}$. The extended coloring thus realizes
the required entry.

Conversely, let $f'$ witness $(L',R')$ at layer $i+1$. Define
$a=f'(v_{i+1})$, let $L$ summarize the restriction of $f'$ to $A_i$, and
set $R=\operatorname{InsR}(R',a,b(v_{i+1}))$. The tuple $R$ is realizable
on $B_i$ by extending any realization of $R'$ with label $a$. Applying
Lemma~\ref{lem:unified-transfer} in reverse shows that the restricted
coloring witnesses $(L,R)$ at layer $i$. The algorithm can therefore
use that predecessor. It enumerates the triple $(L,R',a)$, and the witness
at $v_{i+1}$ ensures that~\eqref{eq:perm-current} holds. Hence the algorithm
reaches $(L',R')$.

At layer $n$ the sole suffix summary is $R^\emptyset$, so
\eqref{eq:perm-invariant} requires a witness in the actual neighbourhood
of every vertex. Along a stored predecessor path, the selected labels
build the recorded prefix summaries by insertion from the empty prefix.
Reading the same labels backwards builds the recorded suffix summaries
from the empty suffix. The recovered labels therefore give a coloring
certified by the accepting entry.
\end{proof}

\begin{theorem}\label{thm:unified-permutation-fixed}
For every fixed $k\geq 1$ and either neighbourhood convention, one can
decide whether an $n$-vertex permutation graph admits a partial
conflict-free coloring with at most $k$ nonzero colors and construct
such a coloring in $O(n^{4k+1})$ time.
\end{theorem}
\begin{proof}
A permutation representation can be found in $O(n+m)$
time~\cite{KratschMcConnellMehlhornSpinrad2006}. At each cut, each of the
$2k$ entries of a left summary has at most $n+1$ possible values, counting
the missing-entry symbol. The same holds for a right summary. Enumerating
all candidate tuples and checking the order, side and distinctness of
their finite ranks gives each summary family in $O(n^{2k})$ time for fixed
$k$. An array recording the top position of each bottom rank allows the
side test in constant time.

At a step there are $O(n^{4k})$ choices of $(L,R',a)$ for fixed $k$.
Each choice determines both $R$ and $L'$ by insertion. Testing the $k$
colors, indexing a dense table by its $4k$ entries and storing a
predecessor all take constant time for fixed $k$. The $n$ steps therefore
take $O(n^{4k+1})$ time in total. Following the predecessor path takes
another $O(n)$ time. For decision alone, two consecutive tables use
$O(n^{4k})$ space. Keeping the predecessors throughout the sweep uses
$O(n^{4k+1})$ space. Correctness follows from Lemma~\ref{lem:unified-dp-invariant}.
\end{proof}

\subsection{Finding an optimum coloring}

\begin{corollary}\label{cor:unified-permutation-exact}
On permutation graphs, both $\chi^*_{\ON}$ and $\chi^*_{\CN}$ and
corresponding optimum colorings can be computed in $O(n^9)$ time.
The open-neighbourhood algorithm reports infeasibility if an isolated
vertex is present.
\end{corollary}
\begin{proof}
The empty graph needs no colors, and every nonempty graph needs at least
one. An isolated vertex precludes an open-neighbourhood coloring. For
closed neighbourhoods, it can be given color~1. On all remaining inputs
Algorithm~\ref{alg:unified-permutation-exact} tests $k=1$ and then $k=2$,
returning the first coloring found. If both tests fail, at least three
colors are necessary. Every permutation graph is AT-free, and
Theorem~\ref{thm:three-colors} gives a three-color solution in each
nontrivial component. The same three colors may be used in every
component. The two tests take $O(n^5)$ and $O(n^9)$ time, respectively. The one-color algorithm in Theorem~\ref{thm:one-color} can also be used for the first test.
Constructing the representation and the possible three-color solution
takes $O(n+m)$ time. Running the procedure once for each choice of
$\varepsilon$ leaves the total bound at $O(n^9)$.
\end{proof}

\begin{algorithm}[htbp]
\DontPrintSemicolon
\caption{An optimum partial conflict-free coloring of a permutation graph}
\label{alg:unified-permutation-exact}
\KwIn{A permutation graph $G$ and $\varepsilon\in\{0,1\}$.}
\KwOut{$\chi^*_\varepsilon(G)$ and an optimum coloring, or \textup{\textsc{Infeasible}}.}
\If{$V(G)=\emptyset$}{\Return{$0$ and the empty coloring}\;}
\If{$\varepsilon=0$ and $G$ has an isolated vertex}{\Return{\textup{\textsc{Infeasible}}}\;}
Construct a permutation representation if necessary\;
\For{$k\gets1$ \KwTo $2$}{
  Run Algorithm~\ref{alg:unified-permutation-fixed} with the representation, $k$ and $\varepsilon$\;
  \If{it returns a coloring $f$}{\Return{$k$ and $f$}\;}
}
Apply Theorem~\ref{thm:three-colors} in each nontrivial component, reusing
colors, and give each isolated vertex color~1\;
\Return{$3$ and the resulting coloring}\;
\end{algorithm}

\section{Graphs that require three colors}\label{sec:sharpness}

\subsection{Closed neighbourhoods on a diameter-two AT-free graph}
\label{sec:closed-tight}

The reductions in Section~\ref{subsec:unified-hardness} give graphs of diameter three. We now give a
diameter-two AT-free graph that also requires three colors for closed
neighbourhoods.

Let $J=C_5[\overline{K_2}]$. Thus $J$ consists of five independent
pairs $X_j=\{x_j^0,x_j^1\}$, with all edges between consecutive pairs
and no other edges. Indices are taken modulo five. Let $G_\star=C_5[J]$.
Write $J_i$ for the $i$th copy of $J$ and $v_{i,j}^e$ for the vertex
corresponding to $x_j^e$ in that copy. Consecutive copies are completely
joined. Each vertex has four neighbours in its own copy and ten in each
of the two adjacent copies. Thus $G_\star$ has 50 vertices and 600
edges and is 24-regular.

To decide whether two colors suffice, consider a single copy of $J$.
Each vertex in the copy has the same external neighbours. Let $a,b$
count the red and blue vertices among these neighbours, and let $r,s$
count the red and blue vertices in the copy. In Table~\ref{tab:closed-tight-boundary},
a count of $2$ means two or more.

\begin{lemma}\label{lem:closed-tight-boundary}
For each external pair $(a,b)$, Table~\ref{tab:closed-tight-boundary}
lists exactly the internal pairs $(r,s)$ that satisfy every vertex
of $J$ in its closed neighbourhood.
\end{lemma}

\begin{table}[htbp]
\centering
\caption{Feasible internal red and blue counts in $J=C_5[\overline{K_2}]$.
All four counts are truncated at two.}
\label{tab:closed-tight-boundary}
\begin{tabular}{@{}c@{\qquad}l@{}}
\toprule
External pair $(a,b)$ & Internal pairs $(r,s)$ \\
\midrule
$(0,0)$ & $(2,2)$ \\
$(0,1)$ & $(0,0),(1,0),(2,0)$ \\
$(0,2)$ & None \\
$(1,0)$ & $(0,0),(0,1),(0,2)$ \\
$(1,1)$ & $(0,0),(1,0),(2,0),(0,1),(0,2)$ \\
$(1,2)$ & $(0,0),(0,1),(0,2)$ \\
$(2,0)$ & None \\
$(2,1)$ & $(0,0),(1,0),(2,0)$ \\
$(2,2)$ & None \\
\bottomrule
\end{tabular}
\end{table}

\begin{proof}
Write $r_j,s_j$ for the actual red and blue counts in $X_j$.
The internal vertices in the closed neighbourhood of $x\in X_j$ are
$x$ and the four vertices of $X_{j-1}\cup X_{j+1}$. Thus $x$ sees
$a+r_{j-1}+r_{j+1}+\ind_{\{x\text{ is red}\}}$ red vertices,
and the corresponding formula gives its blue count. Truncating $a,b$
at two preserves the test for equality to one.

The graph $J$ has diameter two. Two vertices in the same pair have a
common neighbour in either adjacent pair, and two nonconsecutive pairs
have a common adjacent pair. An efficient dominating set in $J$ could
therefore contain at most one vertex, since the closed neighbourhoods
of any two vertices meet. No vertex is universal, as each misses its
partner. Thus $J$ has no efficient dominating set.

\emph{External pairs $(2,2)$, $(2,0)$ and $(2,1)$.}
In the first case every vertex already sees both colors at least twice.
In the second, blue would have to occur exactly once in every closed
neighbourhood of $J$, which would give an efficient dominating set.
In the third, an internal blue vertex would see itself and the external
blue vertex as well as at least two red vertices. Hence every internal
colored vertex is red. Any choice of red vertices works, since the
external blue vertex then witnesses the whole copy. Exchanging the
colors gives the rows for $(0,2)$ and $(1,2)$.

\emph{External pair $(0,1)$.}
Suppose an internal blue vertex $x$ belongs to $X_0$. It needs a unique
red neighbour $y$, which by reflection we may place in $X_1$. The
external blue vertex and $x$ are both adjacent to $y$, so $y$ must use
itself as its red witness. This excludes red vertices in $X_0\cup X_2$.
The partner of $y$ also sees both blue vertices. It has no red neighbour
and must itself be red. Now $x$ sees two red vertices in $X_1$, a
contradiction. Hence only red may occur inside $J$, and any red set
works. This also gives the row for $(1,0)$ by symmetry.

\emph{External pair $(1,1)$.}
If $x$ is internally red and $y$ is internally blue, the diameter bound
gives some $z\in N_J[x]\cap N_J[y]$. This vertex sees each color at
least twice. Conversely, if at most one color occurs internally, an
external vertex of the other color witnesses the entire copy.

\emph{External pair $(0,0)$.}
Both colors must occur, since a single color would give an efficient
dominating set. Suppose $x\in X_0$ is the only red vertex. Its partner
$x'$ and all vertices in $X_2\cup X_3$ see no red, so each must see
blue exactly once. The two blue counts for vertices in $X_2$ differ
only in the contribution of the vertex itself. Their equality forces
both vertices of $X_2$ to be blue or both to be uncolored. The first
choice would give every vertex of $X_3$ two blue neighbours. Thus
$s_2=0$, and the same argument gives $s_3=0$. The blue counts in
$X_2$ and $X_3$ now force $s_1=s_4=1$. But $x'$ sees both of these
blue vertices. This excludes a singleton red class and, by symmetry,
a singleton blue class.

To realize $(2,2)$, color $x_2^0,x_3^1$ blue and $x_3^0,x_4^0$ red.
Leave the other six vertices uncolored. For the vertices in $X_0,X_1,X_2$
and $X_4$, a unique witness is respectively $x_4^0,x_2^0,x_3^0$ and
$x_3^1$. In $X_3$, the red vertex sees only $x_2^0$ in blue, and the
blue vertex sees only $x_4^0$ in red.
\end{proof}

\begin{theorem}\label{thm:closed-tight}
The graph $G_\star=C_5[C_5[\overline{K_2}]]$ is AT-free, has diameter
two, and satisfies $\chi^*_{\CN}(G_\star)=3$.
\end{theorem}

\begin{proof}
An independent triple in $J$ uses at most two of the pairs $X_j$,
because $C_5$ has independence number two. Two members of the triple
are therefore partners. To reach the third vertex, either partner
must first visit a neighbour shared by both partners. Hence the triple
is not asteroidal. The same argument applies to an independent triple in
$G_\star$ that meets two outer copies. Indeed, two members lie in the
same copy, and the first vertex of a path leaving that copy is adjacent
to both. If the triple lies entirely inside one copy, a path avoiding
the neighbours of its third vertex must stay inside the copy. The
AT-freeness of $J$ excludes this last possibility as well. Finally,
two vertices in distinct, nonadjacent copies have a common neighbour
in an intermediate copy. Together with the diameter of $J$, this gives
$\operatorname{diam}(G_\star)=2$.

Suppose that a red--blue coloring satisfies every closed neighbourhood.
The external red and blue counts of $J_i$ are the respective sums of
the internal counts of $J_{i-1}$ and $J_{i+1}$, truncated at two.
If $J_i$ has external pair $(0,0)$, its internal pair is $(2,2)$, so
each adjacent copy has the infeasible external pair $(2,2)$.
The remaining rows of Table~\ref{tab:closed-tight-boundary} allow at
most one internal color. Moreover, any copy containing a red vertex
must see exactly one external blue vertex, and any copy containing a
blue vertex must see exactly one external red vertex. If $J_i$
contained two red vertices, an adjacent copy containing its blue
witness would see both red vertices. By symmetry, every copy contains
at most one colored vertex.

Label each copy $R$, $B$ or $0$ according to its colored vertex, if
any. Each $R$ has exactly one $B$ neighbour in the outer cycle, and
each $B$ has exactly one $R$ neighbour. Each $0$ has two differently
labelled neighbours, since $0,0$, $R,R$ and $B,B$ give the excluded
external pairs $(0,0),(2,0)$ and $(0,2)$, respectively.
The red--blue edges thus match the nonzero labels in pairs. There must
be two or four nonzero labels, since the all-zero assignment fails.
With two, they must be adjacent, leaving three consecutive zeros.
With four, they form a path whose end edges must be red--blue and whose
middle edge must be monochromatic. Its labels are $R,B,B,R$ or
$B,R,R,B$. In either case the remaining zero has two equally labelled
neighbours. This proves the lower bound.

For the upper bound, give $v_{0,0}^0$, $v_{1,0}^0$ and $v_{2,0}^0$
colors $1,2,3$, respectively, and leave all other vertices uncolored.
The color-$2$ vertex witnesses $J_0$ and $J_2$, the color-$1$ vertex
witnesses $J_1$ and $J_4$, and the color-$3$ vertex witnesses $J_3$.
\end{proof}

Choosing one vertex in each outer copy gives an induced $C_5$. In
particular, $G_\star$ lies outside the class of permutation graphs.

\subsection{A permutation graph requiring three open-neighbourhood colors}
\label{per_example_three_color}

Bhyravarapu et al.~\cite{BhyravarapuHartmannHoangKalyanasundaramReddy2024}
gave an interval graph that requires three colors for partial
open-neighbourhood coloring. We show that their example is also a
permutation graph.

\begin{example}\label{ex:permutation-three-colors}
There is a $39$-vertex permutation graph $T$ with $\chi^*_{\ON}(T)=3$
and $\chi^*_{\CN}(T)=2$.
\end{example}
\begin{proof}
Start with the eleven-vertex graph $F_0$ whose maximal cliques, in
order, are
\[
 \{u',u\},\quad \{u'',u\},\quad \{u^*,u,v\},\quad
 \{v,v'\},\quad \{v,v''\},\quad \{w^*,v,w\},\quad
 \{w,w'\},\quad \{w,w''\}.
\]
Replace $u,v,w,u^*,w^*$ by cliques of size three and the six primed
vertices by cliques of size four. Two replacement cliques are
completely joined precisely when their vertices in $F_0$ are adjacent.
The resulting graph $T$ has $5\cdot3+6\cdot4=39$ vertices.

For this graph, Bhyravarapu et al.\ proved that every full
open-neighbourhood conflict-free coloring uses at least four colors.
A partial two-coloring of $T$ could be extended to a full three-coloring
by giving every uncolored vertex a fresh color. Every old witness would
still be unique. Thus $\chi^*_{\ON}(T)\ge 3$.

For each vertex of $F_0$, the maximal cliques containing it occur
consecutively in the displayed order. The first and last of their
indices give the endpoints of an interval. Two intervals meet precisely
when their vertices are adjacent. Repeating each interval three or four
times gives an interval representation of $T$. Directing each
complement edge from the interval on the left to the one on the right
gives a transitive orientation of $\overline T$.

There is also a transitive orientation of $F_0$. Direct the edges at
$u$ and $w$ away from these vertices and direct the remaining edges
towards $v$. The only directed paths of length two are
$u\to u^*\to v$ and $w\to w^*\to v$, and each has its forward
edge to $v$. Give each replacement clique a linear order and direct its
edges forward. Between two cliques, use the orientation of their edge
in $F_0$. A directed two-edge path through three cliques has a forward
edge by transitivity in $F_0$. For a path using fewer cliques, the same
property follows from their linear orders and the common direction of
the edges between them. Hence $T$ is both comparability and
cocomparability, which characterizes permutation graphs.
Theorem~\ref{thm:three-colors} now gives $\chi^*_{\ON}(T)\le 3$.

For closed neighbourhoods, color one vertex in each of the $u$- and
$w$-cliques red and one vertex in the $v$-clique blue. Leave all
other vertices uncolored. Every vertex in the cliques for
$u,v,w,u^*,w^*,v',v''$ sees the unique blue vertex in its closed
neighbourhood. Each of the four remaining cliques sees exactly one
red vertex, in the $u$- or $w$-clique to which it is joined.
To see that one color cannot suffice, consider any $z\in\{u,v,w\}$.
If the $z$-clique has no colored vertex, its two private cliques,
for $z'$ and $z''$, must each contain a colored vertex. Every vertex
in the $z$-clique would then see the color at least twice. Hence the
$u$- and $v$-cliques both contain a colored vertex. Their complete
join again gives two occurrences in a closed neighbourhood.
\end{proof}

\section{Conclusion}
\label{sec:conclusion}

On AT-free graphs a dominating shortest path gives a common three-coloring in linear time. The difficulty is deciding when the third color can be saved. Even for connected cocomparability graphs of diameter three, that decision is NP-hard for each neighbourhood convention. On permutation graphs the two endpoint orders allow us to test for one and two colors and recover an optimum coloring in $O(n^9)$ time.

Two questions remain. Can the running time for permutation graphs be reduced by a more economical test for two colors? And does every permutation graph admit a partial closed-neighbourhood coloring with at most two colors? Example~\ref{ex:permutation-three-colors} shows why the distinction matters. The same graph needs three colors for its open neighbourhoods and only two for its closed neighbourhoods.

\bibliographystyle{plain}
\bibliography{CFON_ref}
\end{document}